\ifdefined\kanjiskip %
  \PassOptionsToPackage{dvipdfmx}{graphicx}
  \PassOptionsToPackage{dvipdfmx}{graphics}
  \PassOptionsToPackage{dvipdfmx}{color}
  \PassOptionsToPackage{dvipdfmx}{xcolor}
  \PassOptionsToPackage{dvipdfmx}{hyperref}
  \PassOptionsToPackage{dvipdfmx}{bookmark}
  \expandafter\def\csname headerps@out\endcsname#1{}
  
\fi
\ifdefined\pdfoutput\else\newcount\pdfoutput\def\JFMfakepdfoutput{}\fi
\documentclass{JFM-FLM_Au}
\ifdefined\JFMfakepdfoutput\let\pdfoutput\undefined\fi

\usepackage{amsmath}
\usepackage{bm}
\usepackage{xcolor}
\usepackage{adjustbox}

\newcommand{\Rrho}{R_\rho}
\newcommand{\KEV}{\mathit{KE}_V}
\newcommand{\KEH}{\mathit{KE}_H}
\newcommand{\PE}{\mathit{PE}}
\newcommand{\Tp}{\mathcal{T}}                           %

\lefttitle{S. Okino}
\righttitle{Journal of Fluid Mechanics}

\title{Invariant solutions in two-dimensional turbulent salt-fingering convection}

\author{Shinya Okino\aff{1}}
\affiliation{\aff{1}Department of Mechanical Engineering, Tokyo Denki University, Japan}

\corresau{Shinya Okino, \email{s.okino@mail.dendai.ac.jp}}

\begin{document}

\maketitle

\begin{abstract}
The elementary processes that constitute turbulent salt-fingering convection are identified by extracting invariant solutions from a two-dimensional direct numerical simulation in a minimal doubly periodic domain.
At Prandtl number $Pr=1$, Schmidt number $Sc=7$ and density ratio $\Rrho=2$, seven periodic solutions, three of which are pre-periodic, and three equilibria are obtained by a Newton--Krylov--hookstep method.
The short-period solutions represent a cycle of meandering, reconnection and amplification of the fingers, and the dominant frequency of most of them agrees with a distinct peak in the frequency spectrum of the turbulent potential energy.
The long-period solutions consist of several such cycles.
One of them has time-averaged potential and kinetic energies within $8\,\%$ of the turbulent values, while another captures an intermittent burst, in which vertically uniform fingers grow and are then disrupted, with the potential energy reaching $7.4$ times the turbulent average.
The ratio of the heat to salt density fluxes of all the periodic solutions is within $2\,\%$ of the turbulent value, although their vertical kinetic energies differ by a factor of up to $2.7$.
These results indicate that the invariant solutions capture the recurrent processes underlying the turbulence, namely the meandering--reconnection--amplification cycle of the fingers and the intermittent bursts.
\end{abstract}

\section{Introduction}

In fluids stratified by two scalars with different molecular diffusivities, typically heat and salinity in the ocean, convection can occur even when the net vertical density gradient is stable, provided that one of the two components is itself unstably stratified.
This double-diffusive instability~\citep{Turner1979,Radko2013} takes two canonical forms, the fingering regime, in which the salinity is destabilising (warm, salty water above cold, fresh water), and the diffusive regime, in which the temperature is destabilising.
In the fingering regime, the instability grows as vertically long structures known as salt fingers.
Salt fingers are themselves unstable to vertically varying disturbances~\citep{Holyer1984}, and eventually evolve into a turbulent state in which blobs of fluid lighter or heavier than their surroundings rise or sink irregularly~\citep{Shen1995}.
Linear theory predicts the width and the growth rate of the fingers, but neither the amplitude at which they equilibrate nor how the turbulent state is sustained after their breakdown.

A global climatological survey~\citep{You2002} finds that approximately $44\,\%$ of the oceans are susceptible to double-diffusive convection, $30\,\%$ to the fingering regime and $14\,\%$ to the diffusive regime.
The resulting vertical transport of heat and salt affects the large-scale oceanic circulation~\citep[chapter~11]{Radko2013}, for instance through the enhanced mixing in thermohaline staircases~\citep{Schmitt2005}.

The mechanism that sustains turbulence may be understood through invariant solutions of the governing equations, as has been demonstrated for turbulence in parallel shear flows.
In plane Couette flow, \citet{Hamilton1995} minimised the computational domain in which turbulence is sustained, and found that streamwise vortices and streaks are regenerated in a nearly periodic cycle, which is now known as the self-sustaining process (SSP)~\citep{Waleffe1997}.
In such a minimal domain, \citet{Kawahara2001} obtained an exactly periodic solution of the Navier--Stokes equations that exhibits the full regeneration cycle and closely reproduces the mean velocity and the velocity fluctuations of the turbulence.
Steady solutions have also been obtained for plane Couette flow~\citep{Nagata1990}, and the turbulent trajectory has been examined in the phase space in relation to these solutions~\citep{Gibson2008}.

The same approach has been extended to other flows (see \citealp{Kawahara2012,GrahamFloryan2021} for reviews).
For Kolmogorov flow, the turbulent trajectory has been described as a sequence of visits to the neighbourhoods of unstable periodic orbits, and the turbulence statistics as weighted averages over the orbits~\citep{ChandlerKerswell2013,Yalniz2021,Page2024}.
For stratified turbulence driven by a horizontal shear, \citet{LucasCaulfield2017} used periodic orbits to examine the mixing efficiency.
In Rayleigh--B\'enard convection, \citet{Waleffe2015} showed that the heat flux of steady solutions scales with the Rayleigh number similarly to that of the turbulence, and \citet{Liu2024} examined steady elevator modes and the time-dependent states arising from them in a doubly periodic domain.

Double-diffusive convection has also been studied from the viewpoint of dynamical systems, mostly in the diffusive regime.
For a fluid layer between two horizontal boundaries with fixed temperature and salinity, which is an extension of the Rayleigh--B\'enard problem, periodic solutions and their connection to steady solutions have been analysed theoretically~\citep{KnoblochProctor1981}.
Two-dimensional numerical solutions exhibit transitions between periodic, aperiodic and steady convection~\citep{HuppertMoore1976}, and period-doubling cascades leading to chaos have been identified~\citep{Knobloch1986}.

In the fingering regime, on the other hand, the invariant solutions reported so far are, to our knowledge, mainly steady solutions and travelling waves.
Two-dimensional steady solutions have been obtained in a fluid layer between stress-free horizontal boundaries~\citep{Straus1972} and in a doubly periodic domain~\citep{SternRadko1998}.
For a fluid layer between no-slip horizontal boundaries, \citet{Liu2022} computed steady and travelling-wave solutions of equations severely truncated in the horizontal direction, and reported that chaotic states in their direct numerical simulations (DNS) visit the neighbourhoods of some of the unstable solutions.
The turbulent state in a vertically unbounded domain has been studied mainly through theoretical models.
\citet{Radko2008} described the coherent dipolar eddies observed near neutral density stratification, termed double-diffusive modons, by an asymptotic expansion for density ratios close to unity, and proposed a model for the vertical fluxes based on this solution.
\citet{RadkoSmith2012} predicted the equilibrium fluxes by assuming that the growth rates of the fingers and of their secondary instabilities are comparable.
These models explain the vertical fluxes, but do not describe the temporal evolution through which the turbulent state is sustained.

In this study, we extract invariant solutions from the turbulent state of two-dimensional salt-fingering convection, and use them to identify the elementary processes that constitute the turbulence.
Following the strategy of \citet{Hamilton1995}, we first determine a minimal doubly periodic domain in which irregular fluctuations persist, and find that the flow in this domain exhibits an approximately periodic oscillation (\S\ref{sec_mini}).
Periodic and steady solutions are then computed by a Newton--Krylov--hookstep method, using states of the DNS as initial guesses.
We present periodic solutions with short periods (\S\ref{sec:short}) and long periods (\S\ref{sec:long}), compare their frequency spectra with that of the turbulence (\S\ref{sec:turb}), and finally describe the steady solutions (\S\ref{sec:eq}).

\section{Formulation and numerical method}
\label{sec:form}

We consider a Boussinesq fluid stratified by temperature $T_{\mathrm{tot}}^*$ and
salinity $S_{\mathrm{tot}}^*$, with quiescent linear background profiles
$\bar T^*(z^*)$ and $\bar S^*(z^*)$
(where $z^*$ is the vertical coordinate, $\mathrm{d}\bar T^*/\mathrm{d}z^*>0$ and $\mathrm{d}\bar S^*/\mathrm{d}z^* >0$).
The total density is given by a linear combination of temperature and salinity,
\begin{equation}
  \rho_{\mathrm{tot}}^* = \rho_0^*\left[1 - \alpha_T^*(T_{\mathrm{tot}}^*-T_0^*) + \beta_S^*(S_{\mathrm{tot}}^*-S_0^*)\right],
  \label{eq:eos-total}
\end{equation}
where $\alpha_T^*$ and $\beta_S^*$ are the thermal expansion and haline contraction coefficients and $T_0^*$ and $S_0^*$ are the reference temperature and salinity. 
Decomposing temperature and salinity into their backgrounds and perturbations, i.e.\
$T_{\mathrm{tot}}^*=\bar T^*(z^*)+T^{\prime *}$ and $S_{\mathrm{tot}}^*=\bar S^*(z^*)+S^{\prime *}$, we obtain from (\ref{eq:eos-total}) a background density
field with a negative (i.e.\ gravitationally stable) gradient
\begin{equation}
  \frac{\mathrm{d}\bar\rho^*}{\mathrm{d}z^*} = \rho_0^*\left(-\alpha_T^*
  \frac{\mathrm{d}\bar T^*}{\mathrm{d}z^*} + \beta_S^*\frac{\mathrm{d}\bar
  S^*}{\mathrm{d}z^*}\right)<0,
  \label{eq:mean-density-grad}
\end{equation}
and a density perturbation
\begin{equation}
  \rho^{\prime *} = \rho_0^*\left(- \alpha_T^* T^{\prime *} + \beta_S^* S^{\prime *}\right).
  \label{eq:eos}
\end{equation}
Throughout this paper, a variable with an asterisk denotes a dimensional quantity, while a variable without an asterisk denotes a non-dimensional quantity. 
The flow is governed by the continuity equation, the Navier--Stokes equation for the velocity $u_i^*$ and the pressure perturbation $p^{\prime *}$ under the Boussinesq approximation, and the transport equations for temperature and salinity perturbations.

We non-dimensionalise the governing equations using the finger scale \citep{Stern1960,BainesGill1969} 
\begin{equation}
d^* = \left[\frac{\nu^*\kappa_T^*}{g^*\alpha_T^* (\mathrm{d}\bar T^*/\mathrm{d}z^*)}\right]^{1/4}
\end{equation}
as the length scale, $\nu^*/d^*$ as the velocity scale, $(\mathrm{d}\bar T^*/\mathrm{d}z^*)d^*$ and
$(\mathrm{d}\bar S^*/\mathrm{d}z^*)d^*$ as the temperature and salinity scales, respectively, where $\nu^*$ is the kinematic viscosity, $\kappa_T^*$ is the thermal diffusivity, and $g^*$ is the gravitational acceleration.
Hereafter we drop the primes on the non-dimensional quantities for simplicity.
This gives the non-dimensional governing equations
\begin{gather}
  \frac{\partial u_i}{\partial x_i} = 0, \label{eq:continuity}\\
  \frac{\partial u_i}{\partial t} + u_j\frac{\partial u_i}{\partial x_j}
  = -\frac{\partial p}{\partial x_i} + \frac{\partial^2 u_i}{\partial x_j^2}
  - \frac{1}{PrR_\rho}\left(-R_\rho T + S \right)\delta_{i3}, \label{eq:momentum}\\
  \frac{\partial T}{\partial t} + u_j\frac{\partial T}{\partial x_j} 
  = \frac{1}{Pr}\frac{\partial^2 T}{\partial x_j^2}-u_3, \label{eq:temperature}\\
  \frac{\partial S}{\partial t} + u_j\frac{\partial S}{\partial x_j}
  = \frac{1}{Sc}\frac{\partial^2 S}{\partial x_j^2}-u_3, \label{eq:salinity}
\end{gather}
where $(u_1,u_2,u_3)=(u,v,w)$ and $(x_1,x_2,x_3)=(x,y,z)$. 
The non-dimensional parameters are the Prandtl number $Pr=\nu^*/\kappa_T^*$, the Schmidt number $Sc=\nu^*/\kappa_S^*$ (where $\kappa_S^*$ is the haline diffusivity), and the density ratio
\begin{equation}
\Rrho = \frac{\alpha_T^* (\mathrm{d}\bar T^*/\mathrm{d}z^*)}{\beta_S^*(\mathrm{d}\bar S^*/\mathrm{d}z^*)}.
\end{equation}
The density ratio satisfies $R_\rho >1$ since $R_\rho-1=(-\mathrm{d}\bar{\rho}^*/\mathrm{d}z^*)/[\rho_0^* \beta_S^* (\mathrm{d}\bar{S}^*/\mathrm{d}z^*)]>0$. 
Note that the non-dimensional density perturbation appearing implicitly in the buoyancy term of (\ref{eq:momentum}) is
\begin{equation}
\rho = \frac{-R_\rho T + S}{R_\rho-1},
\end{equation}
which is obtained by non-dimensionalising (\ref{eq:eos}) with the density scale
$-(\mathrm{d}\bar{\rho}^*/\mathrm{d}z^*)d^*$. 
It is convenient to define the Froude number 
\begin{equation}
Fr=\frac{\nu^*}{N^*d^{*2}}=\left( \frac{Pr R_\rho}{R_\rho-1}\right)^{1/2},
\end{equation}
where $N^*(=\sqrt{-(g^*/\rho_0^*)(\mathrm{d}\bar{\rho}^*/\mathrm{d}z^*)})$ is the Brunt--V\"ais\"al\"a frequency, since the buoyancy term in (\ref{eq:momentum}) is then simply rewritten as $-(\rho/Fr^2)\delta_{i3}$. 
We fix $Pr=1$ and $Sc=7$ rather than values appropriate for heat and salt in water ($Pr\simeq7$, $Sc\simeq700$) to reduce the computational cost of this initial search for invariant solutions. 
We retain $\Rrho=2$, which is a value typical of the main thermocline of the subtropical gyres in the Atlantic and Indian Oceans~\citep{Schmitt1981} and for which the flow is linearly unstable to salt fingering since the instability condition is $1< R_\rho <Sc/Pr=7$ \citep{Stern1960}.
For these parameters, $Fr=\sqrt{2}$, giving the non-dimensional Brunt--V\"ais\"al\"a period of $T_{BV}=(2\pi/N^*)/(\nu^*/d^{*2})=2\pi Fr \simeq 8.89$. 

We perform two-dimensional DNS (i.e., $v=0$ and $\partial /\partial y=0$) in a domain periodic in $x$ and $z$, using a Fourier--Galerkin spectral method, following the same numerical approach as our earlier study \citep{OkinoHanazaki2019}. 
Each variable $f$ ($=u$, $w$, $T$, or $S$) is expanded as
\begin{equation}
  f(x,z,t) = \sum_{l=-L}^{L}\sum_{n=-N}^{N} \hat f_{l,n}(t)\,
  \exp\left[\mathrm{i}\left(l\alpha_x x + n\alpha_z z\right)\right],
  \label{eq:fourier}
\end{equation}
where $\alpha_x$ and $\alpha_z$ are the fundamental wavenumbers in $x$ and $z$.
The horizontal domain size is fixed at $L_x = 2\pi/\alpha_{x,FG} \simeq 9.0$, where $\alpha_{x,FG}=0.7$ is the wavenumber of the fastest-growing mode in linear stability analysis.
This mode is one of the elevator modes, which are independent of $z$.
They have $u=0$ and $(w,T,S)\propto\cos(kx)\,\mathrm{e}^{\sigma t}$, where $k$ is the horizontal wavenumber and $\sigma$ is the growth rate ($\sigma=0.158$ for $k=\alpha_{x,FG}$).
Since the nonlinear terms vanish identically, an elevator mode is an exact solution of the governing equations at any amplitude, and its energies grow as $\mathrm{e}^{2\sigma t}$.
The flow is initialised by the fastest-growing elevator mode with small-amplitude noise. 
We vary only the vertical domain size $L_z = 2\pi/\alpha_z$ and examine $\alpha_z = 0.2$, $0.4$, $0.6$, and $0.65$ ($L_z \simeq 31.4$, $15.7$, $10.5$, and $9.7$). 
The horizontal Fourier series is truncated at $L=10$, and the vertical series is truncated at $N=42$, $21$, $10$, and $10$ for the four cases above, respectively. 
The nonlinear terms are de-aliased using the 3/2-rule, so that the numbers of grid points in physical space must satisfy $N_x \ge 3L+1$ and $N_z \ge 3N+1$. 
This gives grids of $N_x\times N_z=32\times 128$, $32\times64$, $32\times 32$, and $32\times 32$ points.
For $\alpha_z=0.65$, we additionally performed computations with $L=N=21$ ($N_x\times N_z=64\times64$) and $L=N=42$ ($N_x\times N_z=128\times128$) to confirm that the qualitative behaviour described in \S\ref{sec_mini} does not depend on the truncation.

Time integration follows the approach of \citet{Rogallo1977} in which the diffusive terms are treated analytically using the integrating factor, while the remaining terms are advanced by the fourth-order Runge--Kutta method with a fixed time step $\Delta t=0.01$.
Note that smaller time steps were used for the higher-resolution computations at $\alpha_z=0.65$.

For $\alpha_z=0.6$, the computation with $L=N=10$ was continued to
$t=10^5$, and the energies were recorded at intervals of $0.1$. 
Unless otherwise stated, the statistics of the turbulent state quoted below are averages over $0\le t\le10^5$. 

\subsection{Minimal domain and the approximately periodic state}
\label{sec_mini}

\begin{figure}
\centering
\begin{tabular}{ll}
(a) & (b)\\
\includegraphics[width=0.5\linewidth]{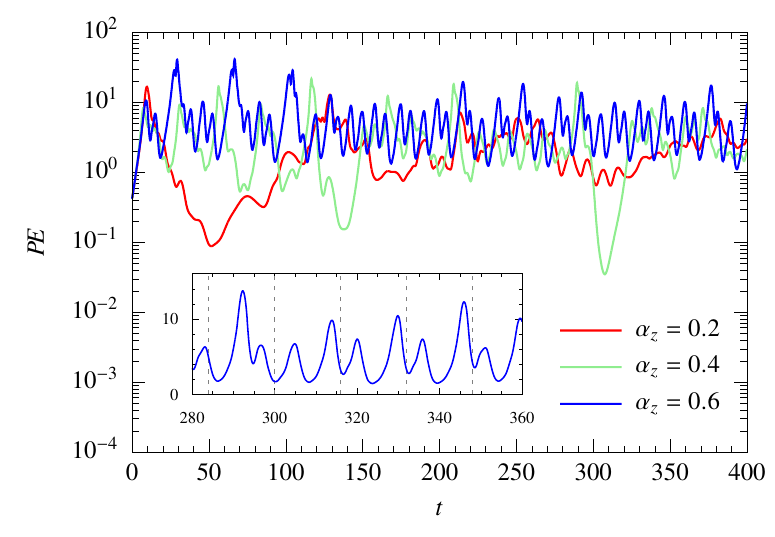} &
\includegraphics[width=0.5\linewidth]{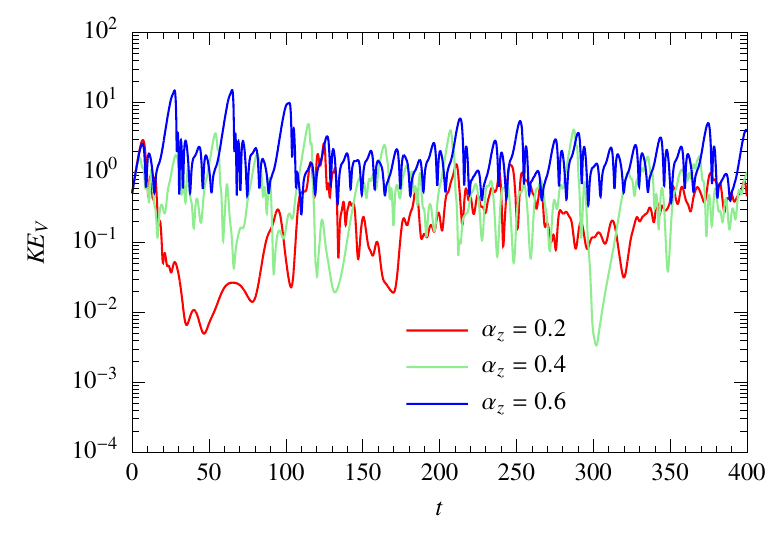} \\
\multicolumn{2}{c}{%
  \begin{tabular}{l}
  (c)\\
  \includegraphics[width=0.5\linewidth]{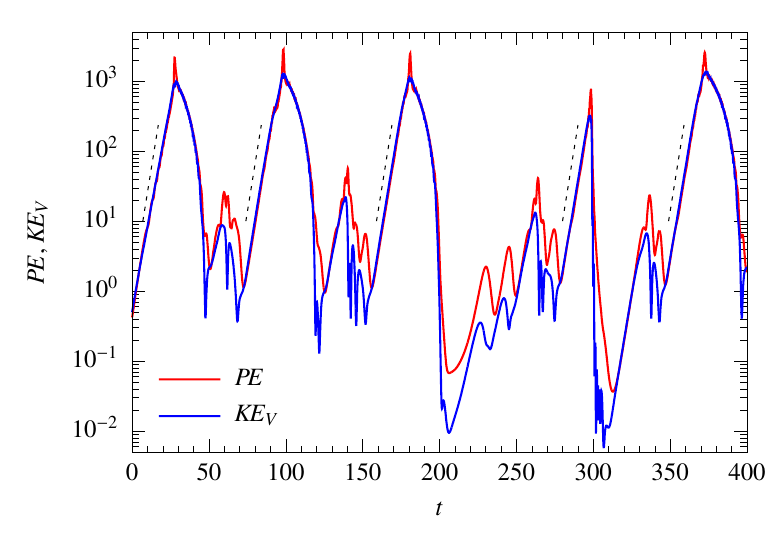}
  \end{tabular}}\\
\end{tabular}
\caption{
Temporal variation of (a) the potential energy $P\!E$, (b) the vertical kinetic energy $K\!E_V$ for $\alpha_z =0.2, 0.4$, and $0.6$, and (c) $P\!E$ and $K\!E_V$ for $\alpha_z=0.65$ computed with $L=N=10$.
The inset in (a) shows an enlarged view of $P\!E$ for $\alpha_z=0.6$ over $280 \le t \le 360$, where the vertical dashed lines are drawn at $t = 284, 300, 316, 332$, and $348$, illustrating the approximate periodicity with $\mathcal{T}\simeq16$.
The dashed lines in panel (c) indicate the growth $\propto \mathrm{e}^{2\sigma t}$ with $\sigma=0.158$, the growth rate of the fastest-growing elevator mode.
}
\label{fig_energy}
\end{figure}

Figure~\ref{fig_energy} shows the temporal variations of the potential energy $\PE = \overline{\rho^2}/(2 Fr^2)$ and the vertical kinetic energy $\KEV = \overline{w^2}/2$, where the overline denotes the spatial average. 
For $\alpha_z=0.2$ and $0.4$ ($L_z\simeq31.4$ and $15.7$), $\PE$ and $\KEV$ vary irregularly, indicating a sustained turbulent state.
Their time averages over $0 \le t\le 3\times10^4$ are
$\langle\PE\rangle=2.81 \times 10^0$ and $\langle\KEV\rangle=4.39 \times 10^{-1}$ for $\alpha_z=0.2$, and
$\langle\PE\rangle=3.11 \times 10^0$ and $\langle\KEV\rangle=5.50 \times 10^{-1}$ for $\alpha_z=0.4$.
In these cases, the flow consists of blobs of density anomaly that meander as they rise or sink under their own buoyancy, as in the turbulent state reported by \citet{Shen1995}.

For $\alpha_z=0.6$ ($L_z\simeq10.5$), in contrast, the temporal variation is dominated by an approximately periodic oscillation with period $\mathcal{T}\simeq16$. 
The energies oscillate twice in this period, i.e.\ with a period of $\Tp/2\simeq8$, which is longer than the period $T_{BV}/2\simeq4.4$ expected for a linear buoyancy oscillation.
The amplitude of the oscillation varies irregularly from cycle to cycle, and the energies occasionally take values much larger or smaller than those in the typical range (see \S\S\ref{sec:long} and \ref{sec:eq}). 
The time averages over $0\le t\le10^5$ are $\langle\PE\rangle=5.48 \times 10^0$ and $\langle\KEV\rangle=1.81 \times 10^0$, about two to four times larger than those for $\alpha_z=0.2$ and $0.4$.
The flow is qualitatively similar to that in the longer domains, with blobs of density anomaly meandering as they rise or sink, but the blobs are more closely packed and fill the domain (cf. figure \ref{fig_flow_po}).

When $\alpha_z$ is increased further, to $\alpha_z=0.65$ ($L_z\simeq9.7$), the initially prescribed fingers do not evolve into turbulence (figure~\ref{fig_energy}c).
Instead, their amplitude grows exponentially in time, with $\PE$ and $\KEV$ increasing at a rate close to $2\sigma$ of the fastest-growing elevator mode (dashed lines in figure~\ref{fig_energy}c).
The energies thus reach values that can be more than an order of magnitude larger than even the maxima for $\alpha_z=0.6$ over $0\le t\le10^5$, before the fingers abruptly collapse, apparently through a Kelvin--Helmholtz instability, and the energies drop sharply.
The fingers then grow again and this sequence repeats.
Similar growth and collapse have been reported for thermal convection in a triply periodic domain~\citep{Calzavarini2006}, where the elevator mode is also an exact, exponentially growing solution of the nonlinear equations, and its breakdown is sensitive to numerical noise and resolution.
Consistently, the same sequence is obtained in the present case with $L=N=10$, $21$, and $42$, although the peak energies and the intervals between the collapses depend on the truncation.
The dynamics in this case are therefore dominated by the repeated growth and collapse of the elevator mode rather than by sustained irregular fluctuations, so that the state is qualitatively different from those for smaller $\alpha_z$.
Among the values examined, $\alpha_z=0.6$ is thus the minimal domain in which irregular fluctuations persist, in the sense of \citet{Hamilton1995}.
A similar tendency has been reported for a vertically short domain in three-dimensional simulations at different parameters~\citep{Traxler2011}, where the secondary instability of the fingers~\citep{Shen1995} is thought to be excluded by the domain, so that the fingers must reach larger amplitudes before they are disrupted.

\subsection{Newton--Krylov--hookstep method to search for invariant solutions}

We use the approximately periodic state obtained at $\alpha_z=0.6$ as an initial guess $(\bm{x}_0, \mathcal{T}_0)$ for a Newton--Krylov--hookstep method~\citep{Viswanath2007}, implemented following the solver of Openpipeflow~\citep{Willis2017}, to solve
\begin{equation}
  \bm{F}(\bm{x},\mathcal{T}) \equiv \bm{\phi}_\mathcal{T}(\bm{x}) - \bm{x} = \bm{0},
  \label{eq:shooting}
\end{equation}
where $\bm{x}$ is the state vector consisting of the Fourier coefficients of the velocity, temperature, and salinity. 
The flow map $\bm{\phi}_t$ advances the initial state $\bm{x}$ by time $t$ through the DNS, i.e., $\bm{\phi}_t(\bm{x}(0))=\bm{x}(t)$.
Given an approximate solution $(\bm{x}_0,\mathcal{T}_0)$, the corrections $(\Delta\bm{x},\Delta\mathcal{T})$ are obtained by solving
\begin{equation}
  \begin{pmatrix}
    \dfrac{\partial\bm{F}}{\partial\bm{x}}(\bm{x}_0,\mathcal{T}_0) & \dfrac{\partial\bm{F}}{\partial\mathcal{T}}(\bm{x}_0,\mathcal{T}_0)\\[2ex]
    \bm{f}(\bm{x}_0)^{\mathrm{T}} & 0
  \end{pmatrix}
  \begin{pmatrix}
    \Delta\bm{x}\\ \Delta\mathcal{T}
  \end{pmatrix}
  =
  \begin{pmatrix}
    -\bm{F}(\bm{x}_0,\mathcal{T}_0)\\ 0
  \end{pmatrix},
  \label{eq:newton}
\end{equation}
where $\bm{f}(\bm{x})=\mathrm{d}\bm{x}/\mathrm{d}t$ is given by the governing equations. 
The first row is the linearisation of (\ref{eq:shooting}), and the second row removes the arbitrariness of the phase along the orbit. 
This system is solved by GMRES until its residual falls below $10^{-3}\|\bm{F}\|$, with the Jacobian--vector products approximated by finite differences, and the step is restricted to a trust region by the hookstep method.
The approximate solution is then updated to $(\bm{x}_0+\Delta\bm{x},\,\mathcal{T}_0+\Delta\mathcal{T})$, and the iteration is regarded as converged when $\|\bm{F}\|/\|\bm{x}\|<10^{-8}$.
We do not restrict the search to any symmetric subspace, and we require the state to return exactly to itself after one period without any spatial shift in $x$ or $z$, i.e., we seek periodic orbits rather than relative periodic orbits.
Equilibria are computed with the same solver by fixing $\Tp$ at a certain value and solving (\ref{eq:shooting}) for $\bm{x}$ only.

Starting from the state at $t=300$ with $\mathcal{T}_0=16$, the Newton iteration converges to an exact unstable periodic orbit with period $\mathcal{T}=15.96$, which is denoted PO16.0 in table~\ref{tab:solutions}.
To confirm that PO16.0 is not an artefact of the truncation, we increased the truncation to $L=N=21$ ($N_x\times N_z=64\times64$), and the solution re-converged with the period and the time-averaged energies ($\langle\PE\rangle$ and $\langle\KEV\rangle$) unchanged to three significant digits.

\subsection{Pre-periodic orbits}
\label{sec:sym}

Besides periodic orbits, we search for pre-periodic orbits, which satisfy 
\begin{equation}
  \mathrm{S}\,\bm{\phi}_{\Tp/2}(\bm{x}) - \bm{x} = \bm{0},
  \qquad \mathrm{S}=\mathrm{S}_x \ \text{or}\ \mathrm{S}_z ,
  \label{eq:ppo}
\end{equation}
where $\mathrm{S}_x$ and $\mathrm{S}_z$ denote the translations by half the domain size, $L_x/2$ and $L_z/2$, in $x$ and $z$, respectively. 
Since the equations are invariant under these translations and $\mathrm{S}^2$ is the identity, (\ref{eq:ppo}) leads to 
$\bm{\phi}_{\Tp}(\bm{x})=\bm{\phi}_{\Tp/2}(\bm{\phi}_{\Tp/2}(\bm{x}))=\bm{\phi}_{\Tp/2}(\mathrm{S}\bm{x})=\mathrm{S}\bm{\phi}_{\Tp/2}(\bm{x})=\mathrm{S}^{2}\bm{x}=\bm{x}$,
i.e.\ a pre-periodic orbit is a periodic orbit with period $\Tp$.
The energies are invariant under $\mathrm{S}$, and hence those of a pre-periodic orbit vary with period $\Tp/2$. 

\section{Results}
\label{sec:results}

Table~\ref{tab:solutions} lists the solutions obtained for the minimal domain ($\alpha_z=0.6$), together with their time-averaged energies and the flux ratio $\gamma$ defined by (\ref{eq:gamma}).
We refer to the periodic solutions with $\Tp\simeq14$--$16$ as short-period solutions, and to those with longer periods as long-period solutions.
The periods of the short-period solutions are about $2.4$ times the $e$-folding time $1/\sigma\simeq6.3$ of the fastest-growing elevator mode ($\sigma=0.158$).

\begin{table}
\centering

\begin{tabular}{lcccccc}
Label & Type & $\mathcal{T}$ & $\langle P\!E \rangle$ & $\langle K\!E_V \rangle$ & $\langle K\!E_H \rangle$ & $\gamma$\\
\hline
PO14.5    & periodic orbit     & 14.45 & $5.14 \times 10^{0}$  & $1.58 \times 10^{0}$  & $5.13 \times 10^{-1}$ & $0.656$\\
PPOx15.0    & pre-periodic orbit & 15.04 & $4.91 \times 10^{0}$  & $1.43 \times 10^{0}$  & $4.73 \times 10^{-1}$ & $0.652$\\
PO16.0    & periodic orbit     & 15.96 & $4.26 \times 10^{0}$  & $1.20 \times 10^{0}$  & $4.17 \times 10^{-1}$ & $0.650$\\
PO32.3 & periodic orbit     & 32.33 & $4.19 \times 10^{0}$  & $1.18 \times 10^{0}$  & $4.10 \times 10^{-1}$ & $0.651$ \\
PO48.3 & periodic orbit     & 48.25 & $4.33 \times 10^{0}$  & $1.23 \times 10^{0}$  & $4.20 \times 10^{-1}$ & $0.652$ \\
PPOz74.9    & pre-periodic orbit & 74.87 & $8.49 \times 10^{0}$  & $3.17 \times 10^{0}$  & $8.33 \times 10^{-1}$ & $0.673$ \\
PPOx77.9    & pre-periodic orbit & 77.94 & $5.22 \times 10^{0}$  & $1.68 \times 10^{0}$  & $4.99 \times 10^{-1}$ & $0.662$ \\
\hline
EQ-1    & equilibrium        & N/A   & $8.99 \times 10^{-2}$ & $1.11 \times 10^{-2}$ & $8.15\times 10^{-3}$ & $0.440$ \\
EQ-2    & equilibrium        & N/A   & $3.37 \times 10^{-1}$ & $4.89 \times 10^{-2}$ & $3.11\times 10^{-2}$ & $0.498$ \\
EQ-3    & equilibrium        & N/A   & $7.85 \times 10^{0}$  & $2.59 \times 10^{0}$  & $4.37\times 10^{-1}$ & $0.646$ \\ \hline
    & turbulence        &    & $5.48 \times 10^{0}$  & $1.81 \times 10^{0}$  & $5.13 \times 10^{-1}$ & $0.663$ \\
\end{tabular}
\caption{
Summary of the solutions found for salt-fingering convection at $Pr=1$, $Sc=7$, $R_\rho=2$, $\alpha_x=0.7$, and $\alpha_z=0.6$. 
Each label consists of the type of solution and its period $\mathcal{T}$ to one decimal place, while for the equilibria the number after the hyphen indexes them in order of increasing $\langle P\!E\rangle$. 
PPOx and PPOz denote pre-periodic orbits with $\mathrm{S}=\mathrm{S}_x$ and $\mathrm{S}_z$, respectively.  
Angle brackets denote time averages, which reduce to averages over one period for a periodic solution.
The bottom row shows the statistics of the turbulent state over $0 \le t \le 10^5$.  
}
\label{tab:solutions}
\end{table}

\subsection{Short-period solutions}
\label{sec:short}

\begin{figure}
\centering
\begin{tabular}{l@{\hspace{0.05\linewidth}}l@{\hspace{0.05\linewidth}}l}
(a) & (b) & (c)\\
\includegraphics[width=0.3\linewidth]{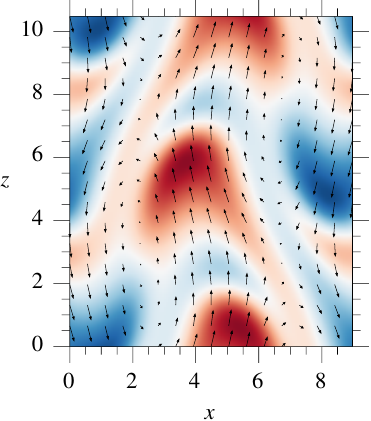} &
\includegraphics[width=0.3\linewidth]{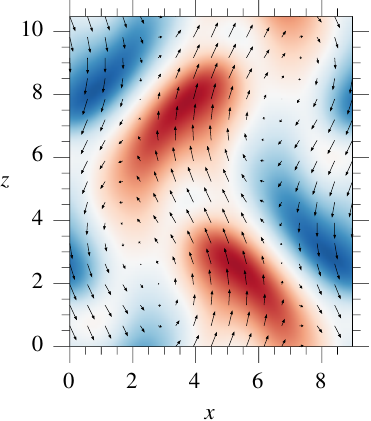} &
\includegraphics[width=0.3\linewidth]{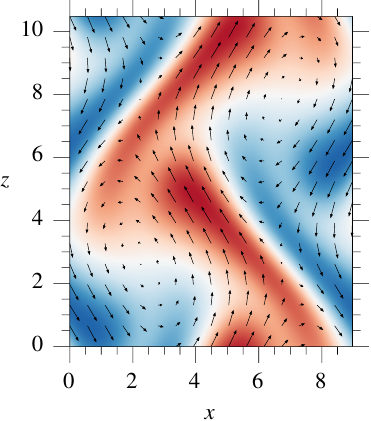} \\
(d) & (e) & (f)\\
\includegraphics[width=0.3\linewidth]{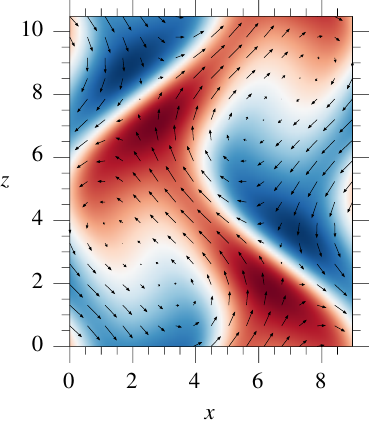} &
\includegraphics[width=0.3\linewidth]{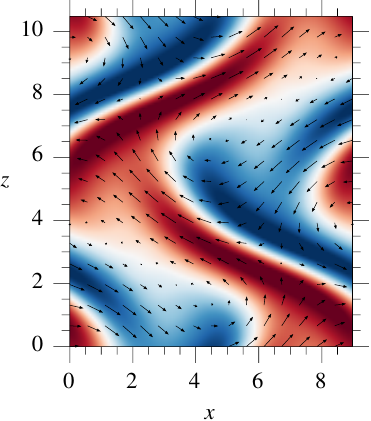} &
\includegraphics[width=0.3\linewidth]{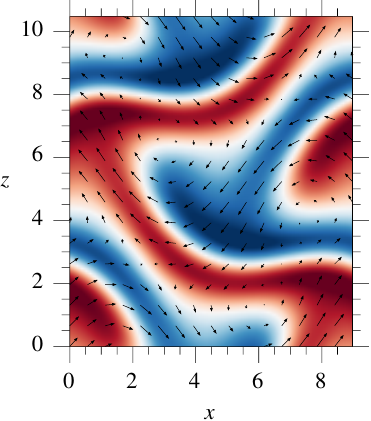} \\
(g) & (h) & (i)\\
\adjustbox{valign=t}{\includegraphics[width=0.3\linewidth]{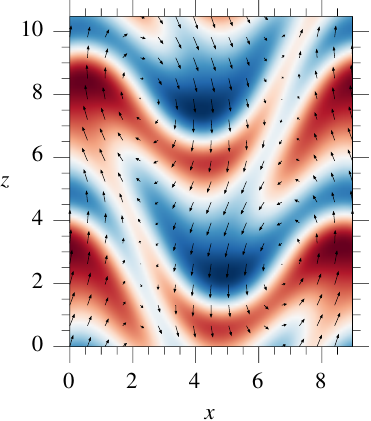}} &
\adjustbox{valign=t}{\includegraphics[width=0.3\linewidth]{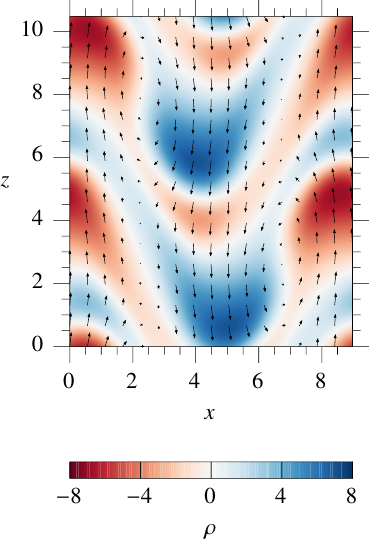}} &
\adjustbox{valign=t}{\includegraphics[width=0.3\linewidth]{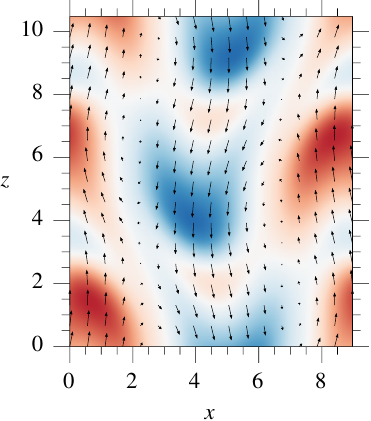}} \\
\end{tabular}
\caption{
Temporal variation of the density perturbation $\rho$ of PO16.0 over the first half of the period ($0 \le t \le \mathcal{T}/2$). 
(a) $t=(0/16)\mathcal{T}$, (b) $t=(1/16)\mathcal{T}$, (c) $t=(2/16)\mathcal{T}$, 
(d) $t=(3/16)\mathcal{T}$, (e) $t=(4/16)\mathcal{T}$, (f) $t=(5/16)\mathcal{T}$, 
(g) $t=(6/16)\mathcal{T}$, (h) $t=(7/16)\mathcal{T}$, and (i) $t=(8/16)\mathcal{T}$. 
Arrows represent the velocity vectors $(u,w)$.
}
\label{fig_flow_po}
\end{figure}

\begin{figure}
\centering
\begin{tabular}{ll}
(a) & (b)\\
\includegraphics[width=0.5\linewidth]{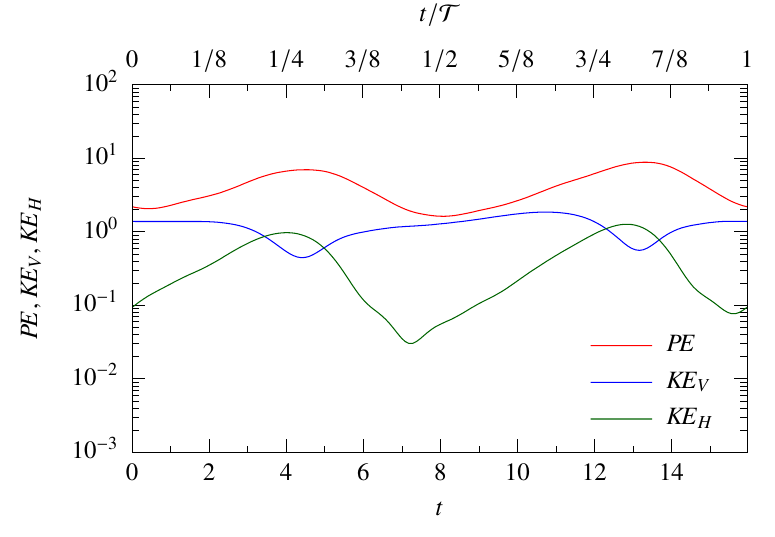} &
\includegraphics[width=0.5\linewidth]{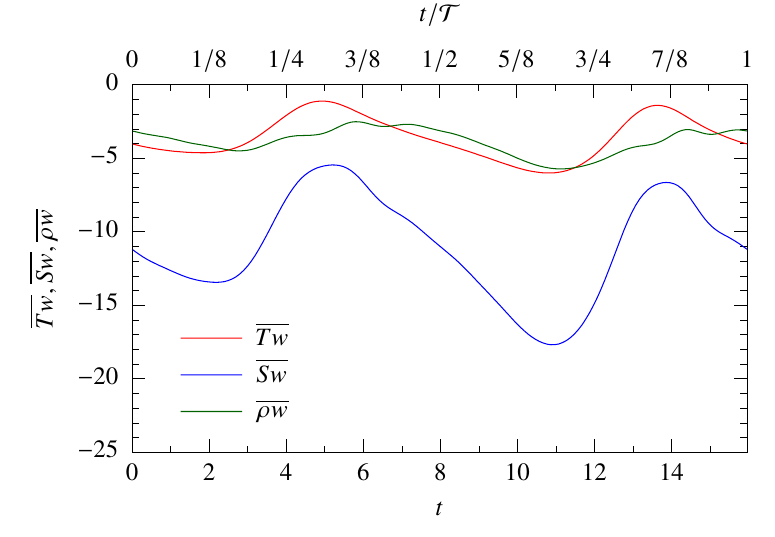} \\
\end{tabular}
\caption{
Temporal variation of (a) the potential and kinetic energies and (b) the vertical scalar fluxes of PO16.0.}
\label{fig_energy_po}
\end{figure}

Figure~\ref{fig_flow_po} shows the density perturbation $\rho$ over the first half-period of PO16.0. 
At $t=0$ (panel a), blobs of light fluid (red) and heavy fluid (blue) are aligned vertically in two columns separated horizontally by about $L_x/2$, with two blobs in each column. 
The flow is nearly vertical, with the horizontal kinetic energy $\KEH=\overline{u^2}/2$ much smaller than the vertical kinetic energy $\KEV$ (cf. figure~\ref{fig_energy_po}a). 
The light blobs rise and the heavy blobs sink, so that the column of light fluid at the centre of the domain forms a rising finger and the column of heavy fluid at $x\simeq0, L_x$ a sinking finger. 
The fingers then meander (panels b--d), as expected from the instability of long steady fingers to vertically varying disturbances described by \citet{Holyer1984}.
The blobs are stretched into inclined sheets, and the light and heavy fluids each form a single meandering band across the domain (panels c, d). 
When the meandering reaches its maximum amplitude (panels e, f), the bands are stretched and thinned near stagnation points of the flow, where they eventually pinch off (panel g), as in the initial breakdown of the fingers observed by \citet{Shen1995}.
The light fluid, initially at the centre of the domain, is thus split into parts near the left and right boundaries, which reconnect vertically to form a new rising finger at $x\simeq0, L_x$, while the heavy fluid likewise forms a new sinking finger at $x\simeq L_x/2$ (panels h, i). 
The vertical flow is amplified as these new fingers form (panels f--i).
At $t=\Tp/2$, the rising and sinking fingers have exchanged their horizontal positions relative to $t=0$, so that the pattern is close to the initial one translated by $L_x/2$. 
The second half of the period repeats a similar sequence in the shifted position. 
One period of PO16.0 thus consists of two successive meandering--reconnection--amplification cycles of the fingers.

Figure~\ref{fig_energy_po}(a) shows the energies of PO16.0.
The potential energy $\PE$ is larger than both $\KEV$ and $\KEH$ throughout the period.
On average, $\PE$, $\KEV$ and $\KEH$ are in the ratio of about $10:3:1$ (table~\ref{tab:solutions}), although $\KEH$ exceeds $\KEV$ for short intervals around the meandering phase.
When the meandering reaches its maximum amplitude (between panels e and f of figure~\ref{fig_flow_po}), $\KEV$ takes its minimum, while $\PE$ and $\KEH$ are close to their maxima. 
The two halves of the period are similar but not identical.
In the second half, the maxima of $\PE$, $\KEV$ and $\KEH$ are about $30\,\%$ larger than in the first half, and the two maxima of $\PE$ divide the period unevenly ($8.8$ and $7.2$ rather than $\Tp/2 \simeq 8.0$).

Figure~\ref{fig_energy_po}(b) shows the vertical fluxes $\overline{Tw}$, $\overline{Sw}$ and $\overline{\rho w}=(-\Rrho\overline{Tw}+\overline{Sw})/(\Rrho-1)$ of PO16.0. 
Both $\overline{Tw}$ and $\overline{Sw}$ are negative throughout the period, i.e.\ heat and salt are each transported down their own background gradients ($\mathrm{d}\bar T^*/\mathrm{d}z^*>0$ and $\mathrm{d}\bar S^*/\mathrm{d}z^*>0$).
The downward salt flux releases potential energy from the unstably stratified salinity field, whereas the downward heat flux stores potential energy in the stably stratified temperature field.
The density flux $\overline{\rho w}$ represents the net of these two contributions.
Since $|\overline{Sw}|$ exceeds $\Rrho|\overline{Tw}|$, the release dominates, yielding a negative density flux $\overline{\rho w}$, which is counter-gradient because $\mathrm{d}\bar\rho^*/\mathrm{d}z^*<0$.
Heavy fluid thus sinks and light fluid rises on average, converting potential energy into kinetic energy.

The efficiency of this energy release is measured by the flux ratio
\begin{equation}
  \gamma=\frac{\alpha_T^*\langle \, \overline{w^*T^{\prime *}}\, \rangle}{\beta_S^*\langle \, \overline{w^*S^{\prime *}}\, \rangle}
  =\frac{\Rrho\langle \, \overline{Tw}\, \rangle}{\langle \, \overline{Sw}\, \rangle},
  \label{eq:gamma}
\end{equation}
i.e.\ the ratio of the averaged density fluxes due to heat and salt, where the angle brackets denote the time average.
Since $\langle\,\overline{\rho w}\,\rangle=\langle\,\overline{Sw}\,\rangle(1-\gamma)/(\Rrho-1)$ with $\langle\,\overline{Sw}\,\rangle<0$, the averaged density flux is negative only if $\gamma<1$, which is therefore a necessary condition for the motion to be sustained.
For reference, consider an elevator mode with horizontal wavenumber $k$ and growth rate $\sigma$ (\S\ref{sec:form}).
Equations (\ref{eq:temperature}) and (\ref{eq:salinity}) then give $T=-w/(\sigma+k^2/Pr)$ and $S=-w/(\sigma+k^2/Sc)$, so that $\gamma=\Rrho\, \overline{Tw}/\overline{Sw}=\Rrho(\sigma+k^2/Sc)/(\sigma+k^2/Pr)$, independent of time and amplitude~\citep{Schmitt1979}.
This gives $\gamma=0.704$ for the fastest-growing mode ($k=\alpha_{x,FG}=0.70$ and $\sigma=0.158$).
PO16.0 has $\gamma=0.650$, which is smaller than that of the fastest-growing mode but within $2\,\%$ of the turbulent value $0.663$ (table~\ref{tab:solutions}).
A smaller $\gamma$ implies a more efficient release of potential energy, since the density flux is proportional to $1-\gamma$, which is $18\,\%$ larger for PO16.0 than for the fastest-growing mode.

\begin{figure}
\centering
\includegraphics[width=0.6\linewidth]{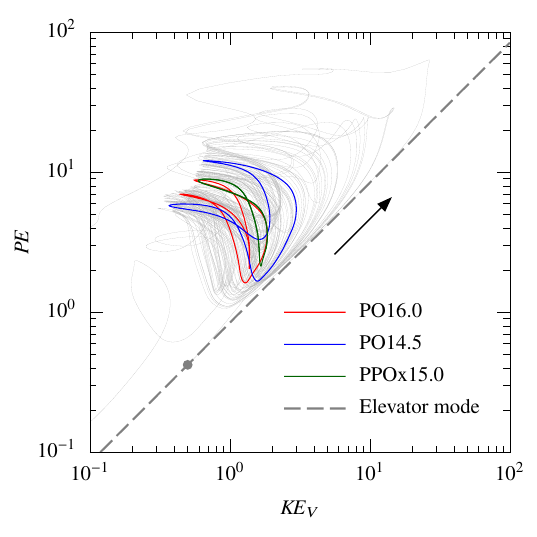}
\caption{
Two-dimensional projection of the phase space spanned by the potential energy and the vertical kinetic energy, showing the locations of the obtained short-period solutions. 
The grey curve denotes the turbulent trajectory for $0\le t \le 10^3$ with the grey dot marking its initial condition.
The grey dashed line represents the fastest-growing elevator mode, an exact solution whose amplitude grows exponentially with time in the direction of the arrow.}
\label{fig_traj}
\end{figure}

A second periodic orbit, PO14.5, was obtained independently from a
different approximately periodic segment of the DNS ($t=432$, $\Tp_0=14$).
Its cycle is qualitatively the same as that of PO16.0, but its amplitude is larger as shown in figure~\ref{fig_traj}, and $\langle\PE\rangle$ and $\langle\KEV\rangle$ are about $20\,\%$ and $30\,\%$ larger than those of PO16.0, respectively (table~\ref{tab:solutions}). 

A pre-periodic orbit, PPOx15.0, which satisfies (\ref{eq:ppo}) with $\mathrm{S}=\mathrm{S}_x$, was obtained from both PO16.0 and PO14.5 as initial guesses.
Its period and energies lie between those of the two periodic orbits (figure~\ref{fig_traj} and table~\ref{tab:solutions}).

The time-averaged potential and vertical kinetic energies of all the solutions described in this section are smaller than those of the turbulence (table~\ref{tab:solutions}).
In the next subsection, we report long-period solutions, some of which have energies comparable to or larger than those of the turbulence.

\subsection{Long-period solutions}
\label{sec:long}

Two long-period solutions, PO32.3 and PO48.3, with periods approximately twice and three times that of PO16.0, were obtained by using PO16.0 as the initial guess with $\mathcal{T}_0=32$ and $48$, respectively.
Their periods are $2.03$ and $3.02$ times that of PO16.0, and their averaged energies differ from those of PO16.0 by at most $2.5\,\%$. 
They are therefore distinct solutions rather than PO16.0 traversed repeatedly, but whether they bifurcate from PO16.0 has not been examined.

\begin{figure}
\centering
\begin{tabular}{ll}
(a) & (b)\\
\includegraphics[width=0.5\linewidth]{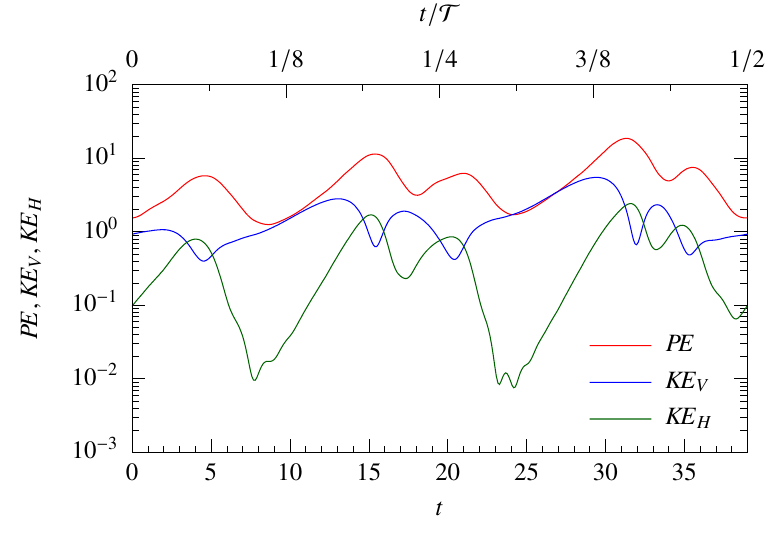} &
\includegraphics[width=0.5\linewidth]{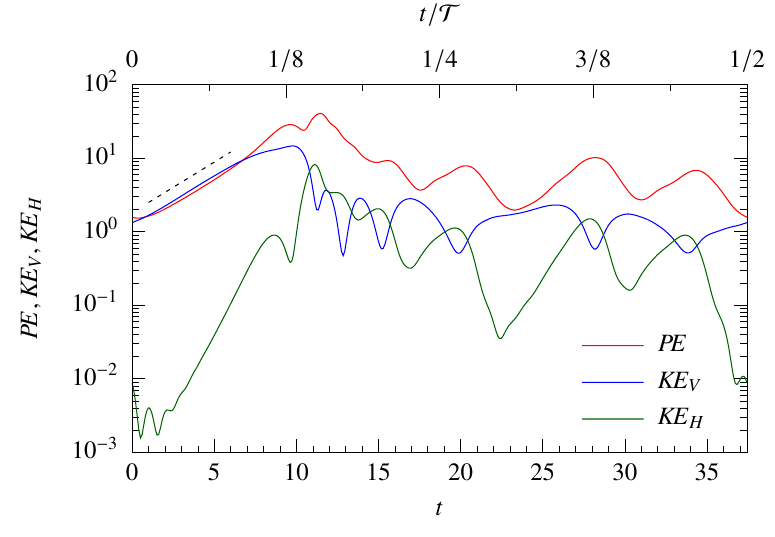} \\
\end{tabular}
\caption{
Temporal variation of the potential and kinetic energies of (a) PPOx77.9 and (b) PPOz74.9 over half the period, which suffices for a pre-periodic orbit.
The dashed line in panel (b) indicates the growth $\propto \mathrm{e}^{2\sigma t}$ with $\sigma=0.158$, the growth rate of the fastest-growing elevator mode.
}
\label{fig_energy_po_long}
\end{figure}

\begin{figure}
\centering
\includegraphics[width=0.6\linewidth]{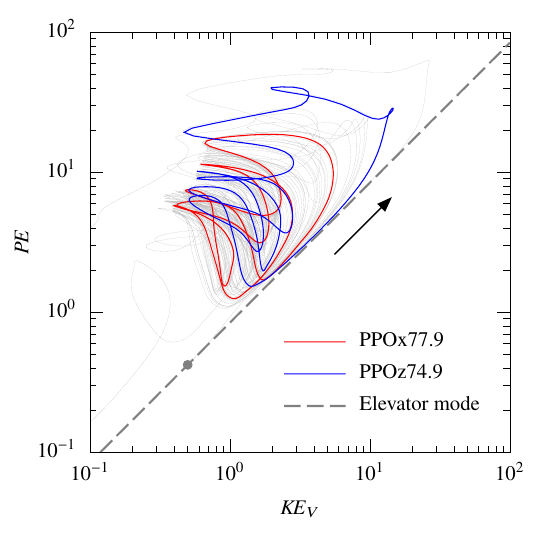}
\caption{
Same as figure~\ref{fig_traj}, but for two of the long-period solutions, PPOx77.9 and PPOz74.9.
}
\label{fig_traj_long}
\end{figure}

Two further solutions with long periods, PPOx77.9 and PPOz74.9, were obtained from initial guesses taken at $t=223$ and $t=18$ in figure~\ref{fig_energy}, respectively.
PPOx77.9 is pre-periodic with respect to $\mathrm{S}_x$, so that its energies repeat with period $\Tp/2=38.97$ (figure~\ref{fig_energy_po_long}a).
Of all the solutions found in the present study, its $\langle\PE\rangle$ and $\langle\KEV\rangle$ are the closest to those of the turbulence ($95\,\%$ and $93\,\%$ of the turbulent averages, respectively).
Whereas the energies of PO16.0 have two local maxima per period (figure~\ref{fig_energy_po}), those of PPOx77.9 have ten, at irregular intervals.
Their amplitudes, with $\PE$ and $\KEV$ ranging from about $1.3$ to $19$ and from $0.4$ to $5.5$, respectively, are comparable to those of the turbulent fluctuations (figure~\ref{fig_traj_long}).
The flow fields (not shown) indicate that each of the ten oscillations consists of the meandering--reconnection--amplification cycle of the fingers, as in PO16.0, although the duration of the amplification phase varies (figure~\ref{fig_energy_po_long}a).

PPOz74.9 is pre-periodic with respect to $\mathrm{S}_z$, so that its energies repeat with period $\Tp/2=37.43$ (figure~\ref{fig_energy_po_long}b).
Its energies make a large excursion, hereafter referred to as a burst, once per half-period, far beyond the range of the other solutions, with $\PE$ reaching $40.6$, i.e.\ $7.4$ times the turbulent average.
To confirm that this large-amplitude solution is not an artefact of the truncation, we recomputed it with the truncation wavenumbers doubled ($L=N=21$), and found that the solution persists, with its period and averaged energies agreeing with those in table~\ref{tab:solutions} to three significant digits.

The burst is preceded by the growth of an elevator mode.
For $0\le t\lesssim10$ in figure~\ref{fig_energy_po_long}(b), $\KEH$ remains much smaller than $\KEV$, as expected for an elevator mode with $u=0$, and $\KEV$ and $\PE$ grow at nearly the same rate, which is close to $2\sigma=0.316$ of the fastest-growing elevator mode.
In the phase space, the trajectory during this growth follows the elevator mode (grey dashed line in figure~\ref{fig_traj_long}) and leaves it at the burst.
The fingers thus grow in the same way as at $\alpha_z=0.65$ (\S\ref{sec_mini}), but they are disrupted at a much smaller amplitude.
At this stage ($t\simeq11$), $\KEH$ increases rapidly and exceeds $\KEV$, and $\PE$ takes its maximum.
The burst is followed by the meandering--reconnection--amplification cycle of the fingers.
After $t\simeq17$, the cycle is repeated three times by the end of the half-period (figure~\ref{fig_energy_po_long}b), with amplitudes and intervals comparable to those of PO16.0.

\subsection{Comparison of frequency spectra}
\label{sec:turb}

\begin{figure}
\centering
\begin{tabular}{l}
(a)\\
\includegraphics[width=0.7\linewidth]{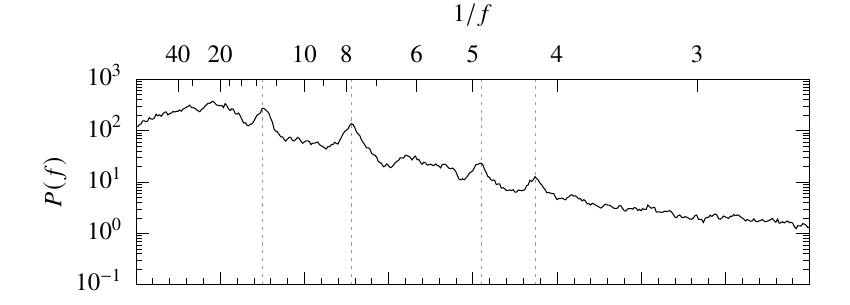} \\
(b)\\
\includegraphics[width=0.7\linewidth]{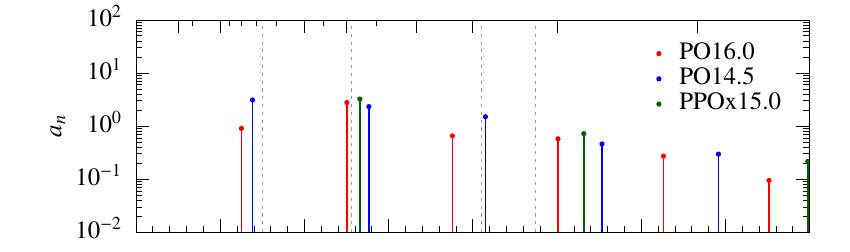} \\
(c)\\
\includegraphics[width=0.7\linewidth]{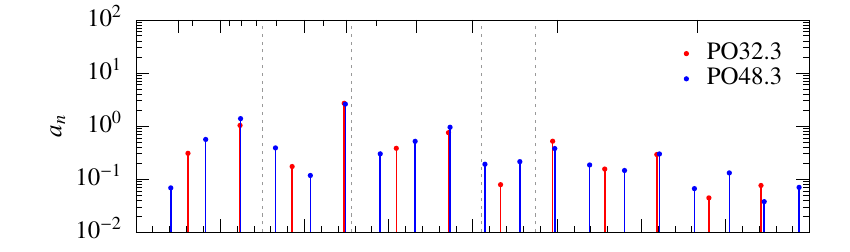} \\
(d)\\
\includegraphics[width=0.7\linewidth]{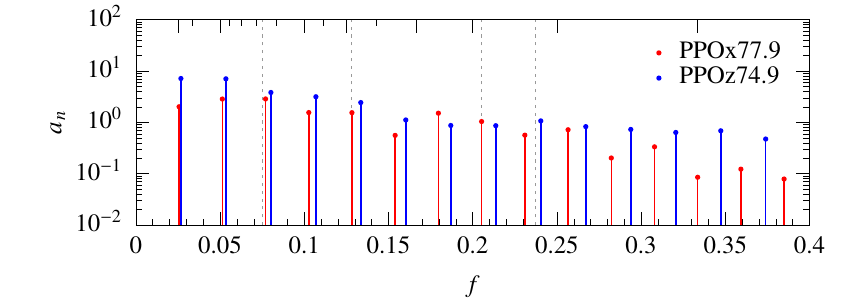} \\
\end{tabular}
\caption{
(a) Power spectral density $P(f)$ of the potential energy of the turbulent state for $0\le t\le10^5$.
(b--d) Amplitudes $a_n$ of the Fourier series of the potential energy of (b) PO16.0, PO14.5 and PPOx15.0, (c) PO32.3 and PO48.3, and (d) PPOx77.9 and PPOz74.9.
The top axis indicates the period $1/f$.
The vertical dashed lines indicate the spectral peaks of the turbulent state at $f=0.075$, $0.128$, $0.205$ and $0.237$.}
\label{fig:spec}
\end{figure}

The periods of the periodic solutions can be compared with the frequency spectrum of the turbulent state.
Figure~\ref{fig:spec}(a) shows the power spectral density $P(f)$ of $\PE$ of the turbulent state for $0\le t\le10^5$, computed by Welch's method with a Hann window of duration $1000$ (i.e.\ $\Delta f=10^{-3}$) and 50\,\% overlap.
Figures~\ref{fig:spec}(b--d) show the amplitudes $a_n$ in the Fourier series $\PE(t)=\langle\PE\rangle+\sum_{n\ge1}a_n\cos(2\pi f_n t+\phi_n)$ of the solutions, where $f_n=n/\Tp_E$ with $\Tp_E$ the period of the energies ($\Tp_E=\Tp$ for a periodic orbit and $\Tp_E=\Tp/2$ for a pre-periodic orbit).
The turbulent spectrum has a broad maximum at $f \simeq 0.03$--$0.05$ (periods $1/f \simeq 20$--$30$), and distinct peaks at $f\simeq 0.075$, $0.128$, $0.205$ and $0.237$ (periods $1/f \simeq13$, $7.8$, $4.9$ and $4.2$).
The same peaks appear in the spectrum of $\KEH$, while they are less pronounced in that of $\KEV$ (not shown).

The broad maximum of the turbulent spectrum lies between the first two harmonics of PPOx77.9 and PPOz74.9 ($f_1 \simeq 0.026$ and $f_2 \simeq 0.052$), which account for $41\,\%$ and $72\,\%$ of their variances, respectively (figure~\ref{fig:spec}d).
The peak at $f\simeq0.075$ is closest to the third harmonic of PPOx77.9 ($f_3=0.077$), which accounts for a further $27\,\%$ of its variance.
The peak at $f\simeq0.128$ coincides with the dominant harmonics, i.e.\ those of largest amplitude, of PO16.0, PPOx15.0, PO32.3 and PO48.3 ($f=0.124$--$0.133$; figure~\ref{fig:spec}b,c).
The period $\simeq16$ of the oscillation observed in the DNS (\S\ref{sec_mini}) therefore appears in the frequency spectrum of $\PE$ at $f\simeq2/16=0.125$, because $\PE$ has two maxima per period, as in PO16.0 (figure~\ref{fig_energy_po}a).
The exception among the short-period solutions is PO14.5, whose dominant harmonic is its fundamental, $f_1=1/\Tp=0.069$, which is closer to the peak at $f\simeq0.075$ than to that at $f\simeq0.128$.
Although PO32.3 and PO48.3 are categorised as long-period solutions, their dominant harmonics lie at $f\simeq0.124$ ($f_4$ and $f_6$), carrying $76\,\%$ and $62\,\%$ of their variance, respectively.
Their second largest harmonics lie at $f\simeq0.062$, close to the fundamental frequency of PO16.0, and those at $f<0.06$ carry only $1\,\%$ and $3\,\%$.
Their spectra thus resemble that of PO16.0 rather than those of PPOx77.9 and PPOz74.9.
The peaks at higher frequencies are presumably harmonics and combinations of these oscillations, e.g.\ $f=0.205\simeq0.075+0.128$.
The turbulent spectrum has a local minimum, not a maximum, near $f=2/T_{BV}\simeq0.225$, the frequency at which the energies vary in a linear buoyancy oscillation and in decaying stratified turbulence \citep{GerzYamazaki1993, OkinoHanazaki2019}.
Overall, the principal features of the turbulent spectrum are associated with two groups of solutions.
The first group, PPOx77.9 and PPOz74.9, corresponds to the broad maximum, and PPOx77.9 also corresponds to the peak at $f\simeq0.075$ (period $1/f\simeq13$).
The second group, PO16.0 and the solutions with similar spectra (PPOx15.0, PO32.3 and PO48.3), corresponds to the peak at $f\simeq0.128$ (period $1/f\simeq7.8$).

\subsection{Equilibria}
\label{sec:eq}

\begin{figure}
\centering
\begin{tabular}{l@{\hspace{0.05\linewidth}}l@{\hspace{0.05\linewidth}}l}
(a) & (b) & (c)\\
\includegraphics[width=0.3\linewidth]{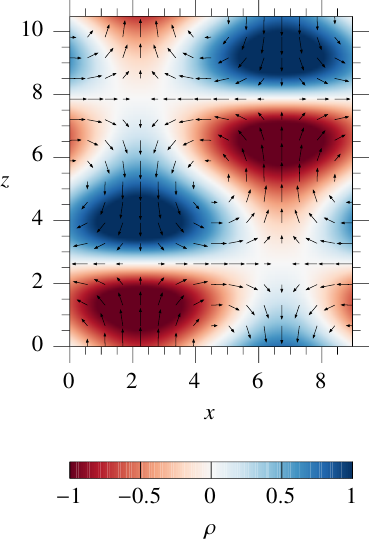} &
\includegraphics[width=0.3\linewidth]{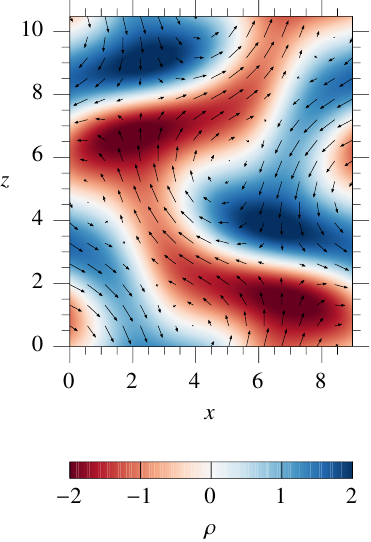} &
\includegraphics[width=0.3\linewidth]{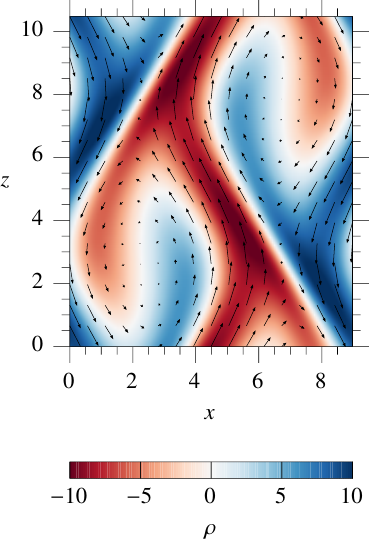} \\
\end{tabular}
\caption{
Density perturbation $\rho$ of the equilibria, (a) EQ-1, (b) EQ-2, and (c) EQ-3. 
Arrows represent the velocity vectors $(u,w)$.
}
\label{fig_flow_eq}
\end{figure}

The three equilibria were obtained by using the states of the DNS at $t=484$, $500$ and $468$ as initial guesses for EQ-1, EQ-2 and EQ-3, respectively. 
Their density perturbations are shown in figure~\ref{fig_flow_eq}.
The spatial structures of EQ-2 and EQ-3 resemble those of PO16.0 at $t=(5/16)\mathcal{T}$ and $(3/16)\mathcal{T}$, respectively (figure~\ref{fig_flow_po}f and d), i.e.\ in the meandering phase of the cycle.
In contrast, EQ-1 resembles none of the snapshots of PO16.0, but is of the same type as the steady solutions reported previously for salt fingers.
Its velocity field is mirror-symmetric about the vertical lines $x=L_x/4$ and $3L_x/4$ and the horizontal lines $z=L_z/4$ and $3L_z/4$ in figure~\ref{fig_flow_eq}(a), while $T$, $S$ and hence $\rho$ are symmetric about the former and antisymmetric about the latter.
Therefore, $w$, $T$ and $S$ vanish on the horizontal lines, and each half of the domain is equivalent to a fluid layer between stress-free boundaries with fixed temperature and salinity, for which \citet{Straus1972} obtained steady solutions.
In addition, more than $99\,\%$ of the variances of $w$, $T$ and $S$ in EQ-1 are contained in the modes $(l,n)=(\pm1,\pm1)$ and $(0,\pm2)$, which dominate the steady fingers of \citet{SternRadko1998} in a doubly periodic domain.
The other two equilibria, EQ-2 and EQ-3, are not mirror-symmetric, but their velocity fields are symmetric and their density perturbations antisymmetric under the rotation by $\pi$ about $(x,z)=(L_x/4,L_z/4)$, as shown in figure~\ref{fig_flow_eq}(b,c).

\begin{figure}
\centering
\includegraphics[width=0.6\linewidth]{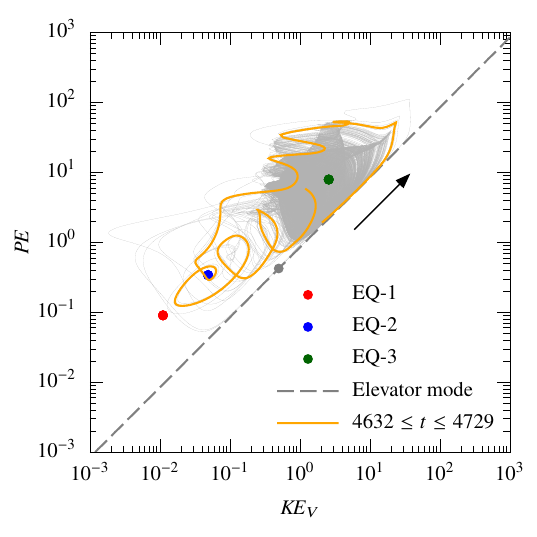}
\caption{
Same as figure~\ref{fig_traj}, but for the equilibria and with the turbulent trajectory for $0\le t \le 3\times 10^4$.
The orange curve shows the turbulent trajectory for $4632\le t\le 4729$.%
}
\label{fig_traj_eq}
\end{figure}

Both EQ-1 and EQ-2 have much smaller energies than the turbulence (table~\ref{tab:solutions}), but the turbulent trajectory occasionally approaches EQ-2.
Figure~\ref{fig_traj_eq} shows an example, in which the trajectory approaches EQ-2 after a burst and then returns to the turbulent region.
EQ-3 has energies comparable to those of the turbulence and lies within the region visited by the turbulence in the energy plane, although proximity in this projection does not necessarily imply proximity in the phase space.

\section{Discussion and conclusion}

We have obtained seven periodic solutions, of which three are pre-periodic, and three equilibria of two-dimensional salt-fingering convection at $Pr=1$, $Sc=7$ and $\Rrho=2$ in a minimal doubly periodic domain.
The short-period solutions represent the meandering--reconnection--amplification cycle of the fingers, and their period is about $2.4$ times the $e$-folding time of the fastest-growing elevator mode.
The long-period solutions consist of several such cycles, and one of them also contains a large burst.

Different solutions are associated with different features of the turbulent state.
The short-period solution PO16.0 and the solutions with similar frequency spectra have harmonics near the spectral peak at $f\simeq0.128$, which corresponds to the approximately periodic oscillation observed in the DNS.
One of the long-period solutions, PPOx77.9, has the time-averaged potential and vertical kinetic energies closest to those of the turbulence, and its harmonics lie near the broad spectral maximum and the peak at $f\simeq0.075$.
The large burst is contained in PPOz74.9, in which $\PE$ reaches $7.4$ times the turbulent average, and corresponds to the occasional large excursions of the energies in the turbulence (figure~\ref{fig_traj_long}).
The relation between the burst and the periodic solutions differs from that in plane Couette flow.
\citet{Kawahara2001} found two periodic solutions, a strongly varying one that reproduces the turbulence statistics and a gently varying one.
They showed that, during a burst, the turbulent trajectory escapes from the neighbourhood of the former, approaches the latter and then returns.
In their case, neither solution contains the burst itself, whereas PPOz74.9 in the present study does.
Similarly, the periodic solutions obtained by \citet{LucasCaulfield2017} in strongly stratified turbulence do not capture the intermittent bursts of high mixing efficiency found in their DNS.
Among the equilibria, EQ-2 is occasionally approached by the turbulent trajectory (figure~\ref{fig_traj_eq}).

The solutions also clarify the mechanisms underlying the turbulent state.
The meandering is attributed to the instability of long fingers to vertically varying disturbances~\citep{Holyer1984}.
In the periodic solutions, it is followed by the reconnection and amplification of the fingers, so that the cycle is closed.
The burst of PPOz74.9 is preceded by the growth of an elevator mode at a rate close to that of the linear theory.
The same growth is observed for a shorter vertical domain ($\alpha_z=0.65$), where it continues to a much larger amplitude before the fingers collapse.
The elevator mode then grows again, and no sustained turbulence is obtained.

In the phase of the cycle in which the blobs are aligned vertically (figure~\ref{fig_flow_po}a,h,i), they resemble the double-diffusive modons of \citet{Radko2008}, i.e.\ coherent dipolar eddies that translate vertically while roughly preserving their structure.
In PO16.0, however, the blobs are soon deformed by the meandering, so that the modon-like motion occupies only part of the cycle.
A quantitative comparison with the modon theory is not justified here, because the theory is an asymptotic expansion for small $\varepsilon=1-\Rrho^{-1}$, and $\varepsilon=0.5$ at the present density ratio $\Rrho=2$ is not small enough.
Continuation of the solutions towards $\Rrho\to1$ would allow such a comparison.

The flux ratios of the seven periodic solutions, $\gamma=0.650$--$0.673$, are all within $2\,\%$ of the turbulent value $0.663$, although their averaged vertical kinetic energies differ by a factor of up to $2.7$.
Among the periodic solutions, the flux ratio is thus insensitive to the amplitude of the motion, whereas the weak equilibria EQ-1 and EQ-2 have smaller values ($0.440$ and $0.498$).
The flux ratio of the fastest-growing elevator mode has been used as a theoretical estimate~\citep{Schmitt1979}, and its value in the present case, $\gamma=0.704$, is $6\,\%$ larger than the turbulent value.
A similar overestimate has been reported for DNS of heat--salt fingers~\citep{Traxler2011}, and \citet{RadkoSmith2012} found it to be approximately $10\,\%$ in three dimensions.

\begin{figure}
\centering
\includegraphics[width=0.7\linewidth]{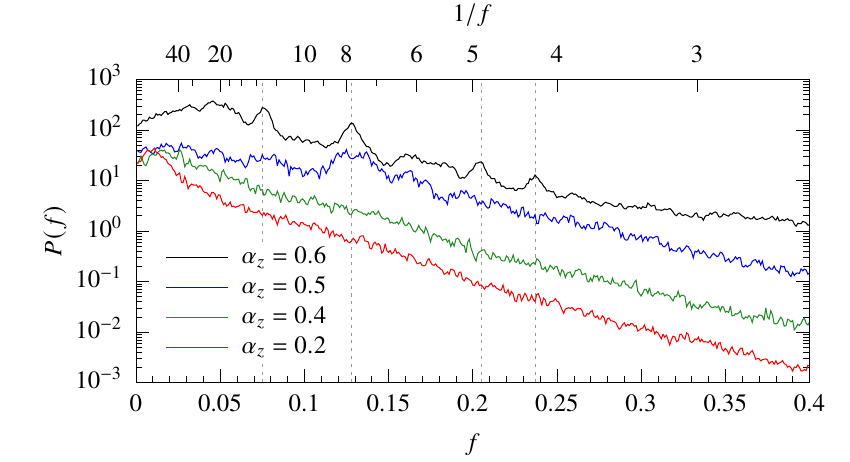}
\caption{Same as figure~\ref{fig:spec}(a), but for $\alpha_z=0.6$, $0.5$, $0.4$ and $0.2$.
The spectra for $\alpha_z\le0.5$ are computed using the data for $0\le t\le3\times10^4$.}
\label{fig:spec_domain}
\end{figure}

The solutions were obtained in a minimal domain, and their relevance to larger domains needs to be examined.
Figure~\ref{fig:spec_domain} compares the spectra of $\PE$ of the turbulent state for different vertical domain sizes, including an additional case of $\alpha_z=0.5$ ($L_z\simeq12.6$).
At $\alpha_z=0.5$, the spectrum still has a broad peak at $f\simeq0.12$--$0.14$, close to the peak at $f\simeq0.128$ for $\alpha_z=0.6$, whereas no distinct peak is found at $\alpha_z=0.4$ and $0.2$.
This suggests that the oscillation associated with PO16.0 and the solutions with similar spectra persists in a slightly larger domain, although its period varies over a wider range.
The peak frequency hardly changes although $L_z$ is $20\,\%$ larger, so that the period is unlikely to be determined by the domain height.
It remains to be examined whether similar solutions exist in larger domains and, if so, whether they fill the domain or are spatially localised, as found in plane Couette flow~\citep{Schneider2010,SchneiderMarinc2010}, pipe flow~\citep{Avila2013} and square-duct flow~\citep{Gepner2025}.

In the present study, the comparison with the turbulence has been limited to the averaged energies and flux ratio, the trajectories in the energy plane and the frequency spectra.
How closely and how often the turbulent trajectory approaches each solution in the full phase space, and whether the turbulence statistics can be reconstructed from the solutions~\citep{Yalniz2021,Page2024}, remain to be investigated.
The present study is also restricted to two dimensions and to a single set of $Pr$, $Sc$ and $\Rrho$, with a diffusivity ratio far from that of heat and salt in water.
Continuation of the solutions to larger $Pr$ and $Sc$, to other $\Rrho$ and to three dimensions is left for future work.

\begin{bmhead}[Acknowledgements.]
This work used computational resources of the supercomputer AOBA provided by the Cyberscience Center, Tohoku University, through the HPCI System Research Project (Project ID: hp240064, hp250134).
The author also acknowledges the use of an AI tool (Claude, Anthropic) for assistance with English editing and text revision.
The author remains fully responsible for the content of the manuscript.
\end{bmhead}

\begin{bmhead}[Funding.]
This work was supported by JST PRESTO, Japan, Grant Number JPMJPR23O3.
\end{bmhead}

\begin{bmhead}[Declaration of interests.]
The author reports no conflict of interest.
\end{bmhead}

\begin{bmhead}[Data availability statement.]
The data that support the findings of this study are available from the author upon reasonable request.
\end{bmhead}

\end{document}